\pdfoutput=1
\documentclass[12pt]{article}

\usepackage[margin=1in]{geometry}
\usepackage{amsmath,amssymb,amsthm,mathtools}
\usepackage{setspace}
\usepackage[authoryear,round]{natbib}
\usepackage{graphicx}
\usepackage{booktabs}
\usepackage{enumitem}
\usepackage{caption}
\usepackage[dvipsnames]{xcolor}
\usepackage[bottom]{footmisc}
\makeatletter
\renewcommand\@makefntext[1]{\noindent\@makefnmark\,#1}
\AtBeginDocument{\let\paper@makefnmark\@makefnmark\let\paper@makefntext\@makefntext}
\g@addto@macro\@maketitle{\let\@makefnmark\paper@makefnmark\let\@makefntext\paper@makefntext}
\makeatother
\usepackage[colorlinks=true,linkcolor=MidnightBlue,citecolor=MidnightBlue,urlcolor=MidnightBlue]{hyperref}

\setlist{itemsep=0.15em,topsep=0.3em}

\theoremstyle{plain}
\newtheorem{theorem}{Theorem}
\newtheorem{proposition}{Proposition}
\newtheorem{lemma}{Lemma}
\newtheorem{corollary}{Corollary}

\newcommand{\T}{\mathcal{T}}

\title{\Large\textbf{The Paradox of Cheap Compute:}\\[0.4em] \textbf{How AI and Human Effort Interact in Contests}\thanks{\looseness=-1 AI helped with model refinement, proofs, wordsmithing, and literature searching. All errors are our own.}\vspace{0.6em}}
\author{David Gill\thanks{\raggedright James Brooke Henderson Professor, Dept. of Economics, Daniels School of Business, Purdue University; dgill.econ@gmail.com.} \and Thomas W. L. Norman\thanks{\looseness=-1 Dept. of Economics and Magdalen College, University of Oxford; thomas.norman@magd.ox.ac.uk.}}
\date{December 18, 2026}

\begin{document}

\hypersetup{pageanchor=false}

\maketitle

\begin{abstract}
\noindent Does cheaper AI make contests for jobs, grants, procurement contracts, and innovation prizes cheaper to fight? To answer this, we study contestants who buy AI drafts, keep the best, and add human input that AI cannot supply, such as domain expertise or proprietary data. A race in drafts is a lottery, so spending on AI compute does not depend on its price. But when AI quality has a ceiling, as when proposals are scored on fixed criteria, more drafts bring contestants' best drafts closer together, making human input more decisive. Cheaper compute therefore raises total spending by increasing spending on human input: the paradox of cheap compute. Cheaper compute can also lower welfare and reinforce initial disparities between contestants. When AI quality has a long tail, as in open-ended discovery, these effects reverse. Competition thus makes AI and human effort complements with a ceiling and substitutes with a long tail.

\bigskip
{\raggedright\noindent\textbf{JEL:} C72, D72, J24, O33.\quad

\textbf{Keywords:} Generative AI; price of compute; human--AI complementarity; innovation; contests; tournaments; best-of-$n$ sampling; extreme-value theory.\par}
\end{abstract}

\thispagestyle{empty}
\clearpage
\hypersetup{pageanchor=true}
\setcounter{page}{1}

\section{Introduction}\label{sec:intro}

Contests, in which a fixed number of prizes go to the best submissions, are ubiquitous. For instance, job seekers compete for positions, researchers for grants, firms for procurement contracts, and inventors for innovation prizes. Generative AI is rapidly changing how people prepare these submissions, from cover letters to grant proposals and procurement bids. Indeed, some researchers have used AI tools to submit more than 40 grant applications in a single round, and the US National Institutes of Health now caps applications at six per investigator per year \citep{nih2025}. A common way to use AI tools is to ask for several drafts and keep the best one. This best-of-$n$ sampling is a simple way to get better output from an AI model by using more computing power, or \emph{compute} \citep{brown2024,snell2025}. As compute becomes cheaper, everyone can keep the best of more drafts. Despite the rapid spread of these tools, we know little about how the price of compute and the nature of the task together affect competition: how much contestants spend, and on what.

Does cheaper AI make these contests cheaper to fight? Since AI lowers the cost of producing a good submission, we might expect the answer to be yes. However, we show that the answer depends on how much room is left at the top of the distribution of AI output. When AI quality has a long tail, as in open-ended discovery, the answer is yes. But when it has a ceiling, as in tasks graded against a rubric, cheaper compute \emph{raises} what contestants spend competing for the same prize, because it increases the marginal value of human effort.

To see why, consider two candidates who apply for one job, and suppose that the employer judges cover letters on how well they address the job's listed requirements. Quality then has a ceiling, because a letter can do no better than fully address every requirement. Some AI drafts address the requirements better than others, so a candidate who asks for more drafts can expect a better letter. As compute becomes cheaper, both candidates keep the best of more drafts, which brings both letters closer to this ceiling, and so closer to each other. Human input that AI cannot supply is then more likely to decide the outcome, so each candidate puts in more effort, for instance to get referrals or better credentials. In practice, human input already appears to count for more: after AI writing tools were introduced, employers on a large online labor platform stopped rewarding customized applications \citep{galdin2025} and gave more weight to applicants' work histories \citep{cui2025}.

In this paper, we develop a model to study how AI and human effort interact in contests. Two identical contestants compete for a prize. Each contestant buys AI drafts, keeps the best one, and adds human input, that is, effort spent on anything AI cannot produce on demand, such as domain expertise, proprietary data, fieldwork, credentials, or referrals. Her score is the quality of her best draft plus her human input, and the higher score wins the prize.

We model the quality of AI drafts using the generalized extreme-value (GEV) distribution, the standard family of distributions for the best of many draws. The GEV distribution has a scale and a shape. A lower scale makes AI output more uniform (that is, less dispersed): every gap in quality between drafts shrinks in proportion. The shape captures the room left at the top, determining what happens to the gap between contestants' best drafts when both buy more compute. With a \emph{ceiling}, the gap shrinks with more compute; tasks graded against a rubric, such as a grant proposal scored on fixed criteria or a procurement bid checked for compliance with a tender, naturally have a ceiling. With a \emph{long tail}, the gap grows with more compute; open-ended discovery, such as finding research ideas or creative concepts, naturally has a long tail, since a rare draft can be worth far more than a typical one. In between, with \emph{steady room}, the gap stays the same.

Our analysis builds on the observation that a race in drafts is a lottery. When contestants choose the same human input, a contestant's chance of winning is her share of all AI drafts, because each draft is equally likely to be the best one. So only relative (not absolute) compute matters for who wins: with equal drafts, buying 1\% more compute raises a contestant's chance of winning by a quarter of a percentage point, which is worth 1\% of a quarter of the prize. In equilibrium, each contestant therefore spends a quarter of the prize on compute, \emph{whatever its price}: when the price falls, contestants simply buy more drafts.

Our main result shows that cheaper compute raises total spending on compute and human input if quality has a ceiling, lowers it if quality has a long tail, and leaves it unchanged under steady room. This result holds wherever a pure-strategy equilibrium exists, and with a ceiling such an equilibrium exists as long as compute is not too cheap. We call the ceiling case the \emph{paradox of cheap compute}. In the Jevons paradox, greater efficiency raises total use of a resource \citep{jevons1865}. In the paradox of cheap compute, by contrast, spending on compute does not change with its price. Instead, cheaper compute raises total spending entirely through more spending on human input.

The key quantity behind our main result is the probability density at zero of the difference in quality between contestants' best drafts, which we call the \emph{tie density}. Intuitively, the tie density measures how likely contestants' best drafts are to be very close in quality. The higher the tie density, the more likely a small edge is to decide who wins, and so the higher the marginal value of human input. With a ceiling, more compute pushes both contestants' best drafts toward the ceiling, and so closer together. The tie density therefore rises, and human input rises with it. With a long tail, more compute spreads the contestants' best drafts apart, so the tie density falls, and human input falls with it. Although AI and human input simply add up in a contestant's score, they interact through competition, becoming complements with a ceiling (cheaper compute raises human input) and substitutes with a long tail (cheaper compute lowers human input). By contrast with these results that depend on shape, the effect of scale is unambiguous: more uniform AI output brings contestants' best drafts closer together, and so always raises human input.

Finally, we study unequal contests, in which one contestant starts with a non-automatable advantage, such as greater domain expertise or better access to proprietary data. When both contestants have the same number of AI drafts, they also choose the same human input in equilibrium, so the underdog does not catch up by working harder. Still, we might expect more compute to level the playing field. With a long tail, it does, because contestants' best drafts spread further apart. But with a ceiling, more compute reinforces the initial disparity: contestants' best drafts move closer together, and so the advantage becomes more decisive. More uniform AI output also brings best drafts closer together, and so makes the advantage more decisive whether quality has a ceiling or a long tail.

Our results have implications for welfare and for the design of contests. With a ceiling, cheaper compute can lower welfare when a contest's only purpose is to allocate a prize, because the extra spending on human input is socially wasteful: the prize goes to one contestant either way. Adding some luck to the ranking could limit this extra spending by making a small edge less decisive; for instance, some research funders already use partial lotteries among applications near the funding line \citep{heyard2022}. With a long tail, cheaper compute lowers spending on human input, but it also makes non-automatable advantages matter less. Employers and funders that want to select the strongest contestant may therefore need to give more weight to advantages such as a strong track record.

\subsection{Related literature}

Our paper contributes to three literatures. First, we contribute to the emerging literature on the economics of generative AI by showing that AI changes how hard people compete even when they have nothing to signal. Related papers emphasize the information content of signals: several study how AI writing assistance changes the screening of applicants \citep{galdin2025,cui2025,cowgill2026,wiles2025}, \citet{cetemen2026} add a market for AI tokens to a career-signaling model, and \citet{hakobyan2026} shows how AI can make peer review a less informative signal of a paper's quality, which weakens incentives to polish papers. Our model has no hidden types. Instead, AI changes how close the contest is, and so the value of human input. Other papers find that content produced with AI tends to be more alike \citep{doshi2024,padmakumar2024,anderson2024,terwiesch2026,qian2026}, although \citet{raghavan2025} shows that competition pushes users of AI toward more varied content. These papers study the content itself, while we study how spending changes when compute becomes cheaper. Our contestants share a common AI model, which connects our paper to work on shared algorithms \citep{kleinberg2021}. Finally, \citet{chen2026} argue that by narrowing skill differences between workers, AI can shift value toward stocks of assets that AI cannot provide. In our model, contestants choose how much to spend on human input not provided by AI, and cheaper compute changes spending even when contestants are identical.

Second, we contribute to the literature on contests by showing how compute changes the noise in the ranking. In this literature, noise is typically given, or chosen as risk \citep{hvide2002}. With identical contestants, less noise raises effort \citep{lazear1981}, and \citet{drugov2020} show that, in general, the right measure of noise is the dispersive order. The shape of noise also governs how the number of contestants affects effort \citep{ryvkin2020,list2020,ales2021} and, with desert concerns, whether a tournament is cheaper than linear relative performance pay \citep{gill2010}. As noise vanishes, contests approach the all-pay auction \citep{hillman1989,baye1996,che2000,ewerhart2017}, which has also been studied with a head start \citep{siegel2009,kirkegaard2012}. Our results on unequal contestants build on the findings that uneven contests are less intense \citep{okeeffe1984,kraekel2004,brown2011} and that noise raises an underdog's chance of winning \citep{kraekel2004}.

Third, we contribute to work on repeated draws outside the context of AI by showing how contestants respond when draws become cheaper. \citet{dahan2001} find that when tests of product concepts become cheaper, a single firm spends less on testing if profit has a ceiling, but more if it has a long tail. In our contest, spending on human input moves the opposite way: the firm in \citet{dahan2001} cares about how good its best draw is, while our contestants care only about being ahead. Closest to our benchmark of steady room, \citet{terwiesch2008} model innovation contests in which effort adds to the best of several Gumbel-distributed experiments, but they solve cases in which contestants choose either effort or experiments, not both. Related work studies stochastic foundations of the lottery contest \citep{jia2008} and extreme values in innovation contests \citep{boudreau2011}. Finally, in research contests, the best draw wins \citep{taylor1995,fullerton1999,baye2003,ozdenoren2026}, so the shape of the distribution does not matter for who wins. In our model, it does, because human input adds to the best draw.

\subsection{Overview of the paper}

The paper proceeds as follows. Section~\ref{sec:model} sets out the model. Section~\ref{sec:benchmark} solves the benchmark of steady room. Section~\ref{sec:paradox} presents our main result, the paradox of cheap compute, and shows when equilibrium exists. Section~\ref{sec:hetero} studies unequal contestants. Section~\ref{sec:implications} discusses testable predictions, welfare, and contest design. Section~\ref{sec:conclusion} concludes. Omitted proofs are in the appendices.

\section{Model}\label{sec:model}

We consider a contest in which two risk-neutral contestants, $i\in\{1,2\}$, compete for a prize of value $V>0$. An evaluator awards the prize to the contestant whose submission scores higher.

\paragraph{The game.} The game is common knowledge, with the following timing:
\begin{enumerate}[label=\arabic*.]
\item \emph{Choices.} Simultaneously, each contestant $i$ chooses a number of AI drafts $n_i>0$ (any real number, as explained below), bought at price $p>0$ per draft, and human input $x_i\ge0$, which costs $c(x_i)=x_i^2/(2k)$. A larger $k>0$ means cheaper human input.
\item \emph{Drafts.} The quality of each draft is an independent draw from a continuous distribution $F$, which is the same for both contestants because they use the same AI model. Each contestant keeps her best draft, whose quality $A_i$ has distribution $F^{n_i}$.
\item \emph{Evaluation.} The evaluator observes the scores $Q_i=A_i+x_i$ and awards the prize to the contestant with the higher score.\footnote{We abstract from noise in evaluation, so that all luck in the ranking comes from the AI drafts. Noise in evaluation would add luck that does not depend on compute; we leave this extension for future work.} Contestant $i$'s payoff is $V$ if she wins, minus the costs $pn_i+c(x_i)$ that she pays whether she wins or not.
\end{enumerate}

Human input is measured in units of quality and captures effort spent on anything the model cannot produce on demand. It includes: (i) developing domain expertise, such as know-how gained from experience; (ii) gathering information the model lacks, such as proprietary data, preliminary results, or findings from fieldwork; (iii) earning credentials that a third party verifies, such as a certification or license; and (iv) securing referrals from people the evaluator trusts, such as previous employers, clients, or collaborators. We assume, as in \citet{taylor1995}, that contestants know the quality of their own drafts, and so can keep the best one. Finally, following the research tournaments of \citet{fullerton1999}, we allow any real $n_i>0$, which we interpret as effective compute.

\paragraph{AI output.} We take $F$ to be a generalized extreme-value (GEV) distribution with shape $\xi$ and scale $\sigma>0$ (without loss of generality, normalizing its location to zero):
\[
F(y)=\exp\!\Big\{-\big(1+\xi y/\sigma\big)^{-1/\xi}\Big\}\ \ \text{for}\ \xi\ne0,\qquad F(y)=\exp\{-e^{-y/\sigma}\}\ \ \text{for}\ \xi=0,
\]
on the values of $y$ for which $1+\xi y/\sigma>0$.\footnote{The case $\xi=0$ is the limit of the case $\xi\ne0$ as $\xi$ tends to zero from either side.} This is the standard family for the best of many draws in extreme-value theory \citep{embrechts1997,dehaan2006}. Quality has an upper bound if $\xi<0$ and a lower bound if $\xi>0$. We assume $-1\le\xi<1$ to keep a draft's density and mean finite. A lower scale $\sigma$ makes AI output more uniform, in the sense that every gap in quality between drafts shrinks in proportion. Here, \emph{more uniform} means less dispersed, not closer to a uniform distribution. As Lemma \ref{lem:bestof} shows, the shape $\xi$ instead governs how more drafts change the spread of the best of $n$ drafts.\footnote{A change in shape does not make output more or less uniform: with the same scale, a lower $\xi$ narrows the gaps between high-quality drafts but widens the gaps between low-quality ones.} Our results rest on a well-known property of this family, called max-stability, which we state next.

\begin{lemma}[Best of $n$]\label{lem:bestof}
The best of $n$ drafts is distributed like a single draft, stretched by a factor $n^{\xi}$ and shifted by a constant $b_n$: it has the same distribution as $b_n+n^{\xi}Y$, where $Y$ is a single draft, with $b_n=\sigma(n^\xi-1)/\xi$ if $\xi\ne0$ and $b_n=\sigma\ln n$ if $\xi=0$.
\end{lemma}

\begin{proof}
For $\xi\ne0$, substituting $b_n=\sigma(n^\xi-1)/\xi$ shows that $1+\xi(b_n+n^\xi y)/\sigma=n^\xi(1+\xi y/\sigma)$, so $b_n+n^\xi y$ is in the support exactly when $y$ is. Raising both sides to the power $-1/\xi$ gives $n^{-1}(1+\xi y/\sigma)^{-1/\xi}$, so $F(b_n+n^\xi y)^n=F(y)$: the chance that the best of $n$ drafts is below $b_n+n^\xi y$ equals the chance that a single draft is below $y$. For $\xi=0$, $F(\sigma\ln n+y)^n=\exp\{-ne^{-\ln n}e^{-y/\sigma}\}=F(y)$.
\end{proof}

Lemma~\ref{lem:bestof} shows that more compute (that is, higher $n$) does two things to a contestant's best draft. First, it shifts the best draft up by $b_n$. When the two contestants buy the same number of drafts, this shift is the same for both and so cancels when their scores are compared. Second, it stretches the randomness of the best draft by the factor $n^\xi$. The shape parameter $\xi$ therefore describes the room left at the top of the quality distribution, and we distinguish three cases.
\begin{itemize}
\item \emph{A ceiling} ($\xi<0$). Quality is bounded above, at $-\sigma/\xi$, and more drafts squeeze the best draft against the ceiling: the stretch factor $n^\xi$ falls as $n$ grows. In the case $\xi=-1$, which we call \emph{exponential shortfall}, the best of $n$ drafts falls short of the ceiling by an exponentially distributed amount with mean $\sigma/n$, so doubling compute halves the expected shortfall.
\item \emph{Steady room} ($\xi=0$). Quality is unbounded above but has a thin, exponential upper tail, and more drafts shift the best draft up without changing its spread: the stretch factor $n^\xi$ is one.
\item \emph{A long tail} ($\xi>0$). Quality has a heavy, Pareto-type upper tail, and more drafts spread the best draft out: the stretch factor $n^\xi$ grows with $n$.
\end{itemize}

\vspace{0.3cm}

\begin{figure}[h]
\centering
\includegraphics[width=\textwidth]{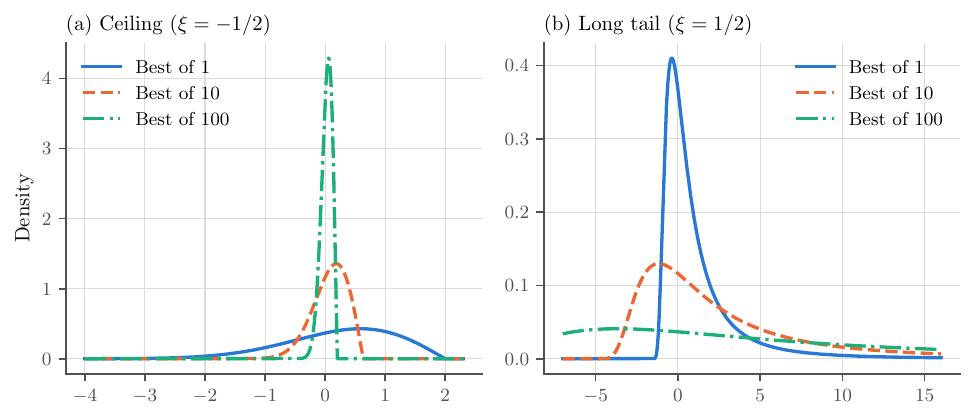}
\caption[Quality of the best of $n$ drafts, net of the shift $b_n$]{{\centering Quality of the best of $n$ drafts, net of the shift $b_n$.\par}\vspace{0.35cm}
Notes: The randomness of the best of a contestant's $n$ drafts is that of a single draft stretched by $n^\xi$ (Lemma~\ref{lem:bestof}). Densities for $n=1$, 10, and 100, with $\sigma=1$. Panel (a): with a ceiling ($\xi=-1/2$), more drafts concentrate the best draft. Panel (b): with a long tail ($\xi=1/2$), more drafts spread it out.}
\label{fig:bestof}
\end{figure}

Figure~\ref{fig:bestof} illustrates. Which case applies depends on how the evaluator judges quality. For example, tasks graded against a rubric are naturally ceiling tasks: a cover letter judged on how well it addresses a job's listed requirements, a grant proposal scored on fixed criteria, or a procurement bid checked for compliance with a tender.\footnote{Consistent with this, \citet{bulla2026} find that scores in a large, rubric-based fellowship competition bunched near the top in 2025, which they tentatively link to AI-assisted optimization of proposals.} Open-ended discovery, such as finding research ideas or creative concepts, is naturally a long-tail task, since a rare draft can be worth far more than a typical one.

\section{A Benchmark: Steady Room}\label{sec:benchmark}

We start with the case of steady room ($\xi=0$), in which the best of a contestant's $n$ drafts is distributed like a single draft shifted up by $\sigma\ln n$ (Lemma~\ref{lem:bestof}). Thus, the expected quality of the best draft grows linearly in the log of compute, as with the Gumbel-distributed experiments of \citet{terwiesch2008}. Two lemmas allow us to solve this case completely. The first holds for any continuous distribution of draft quality.

\begin{lemma}[A race in drafts is a lottery]\label{lem:lottery}
If both contestants choose the same human input, contestant $i$ wins with probability $n_i/(n_i+n_j)$.
\end{lemma}

\begin{proof}
With equal human input, contestant $i$ wins exactly when the single best of all $n_i+n_j$ drafts is one of $i$'s. With whole numbers of drafts, every draft is equally likely to be the best, so this happens with probability $n_i/(n_i+n_j)$. More generally, for any real $n_i,n_j>0$, the best drafts have distributions $F^{n_i}$ and $F^{n_j}$, so $i$ wins with probability
\[
\Pr(A_j<A_i)=\int F(y)^{n_j}\,dF(y)^{n_i}=\int n_iF(y)^{n_i+n_j-1}\,dF(y)=n_i\int_0^1u^{n_i+n_j-1}\,du=\frac{n_i}{n_i+n_j},
\]
where the third step substitutes $u=F(y)$.
\end{proof}

Thus, compute on its own buys a share of the prize in proportion to its quantity, exactly as in the lottery contest of \citet{tullock1980}. This equivalence between taking the best of many draws and buying lottery tickets is known from the literature on innovation contests \citep{fullerton1999,baye2003}. With steady room, human input enters in the same way.

\begin{lemma}[Human input works like extra drafts]\label{lem:extra}
Let $\xi=0$. A contestant with $n$ drafts and human input $x$ has a score distributed as the best of $ne^{x/\sigma}$ drafts. Hence contestant $i$ wins with probability
\[
\frac{n_ie^{x_i/\sigma}}{n_ie^{x_i/\sigma}+n_je^{x_j/\sigma}}.
\]
\end{lemma}

\begin{proof}
With $\xi=0$, $F(y-x)=\exp\{-e^{x/\sigma}e^{-y/\sigma}\}=F(y)^{e^{x/\sigma}}$. So the chance that the score $A+x$ is below $y$ is $F(y-x)^n=F(y)^{ne^{x/\sigma}}$, the chance that the best of $ne^{x/\sigma}$ drafts is below $y$. This is a special property of the Gumbel distribution ($\xi=0$): adding a constant $x$ to the maximum of $n$ draws has exactly the same effect on its distribution as multiplying the number of draws by $e^{x/\sigma}$, yielding the effective number of AI drafts (incorporating the advantage from human input). So contestant $i$'s score is distributed as the best of $n_ie^{x_i/\sigma}$ drafts with no human input, and Lemma~\ref{lem:lottery}, applied to these numbers of drafts, gives the probability.
\end{proof}

Lemma~\ref{lem:extra} shows that each extra $\sigma$ of human input is worth as much as multiplying one's drafts by $e\approx2.7$. The winning probability can be written in the logit form \citep{mcfadden1974}, with exponent $x_i/\sigma+\ln n_i$. Equivalently, it is a lottery in the effective number of drafts $n_ie^{x_i/\sigma}$, which combines compute and human input multiplicatively, as in the multi-activity contests of \citet{arbatskaya2010}. As a result, the game can be solved completely.

\begin{proposition}[Equilibrium with steady room]\label{prop:benchmark}
Let $\xi=0$. The game has a symmetric pure-strategy equilibrium if and only if $kV\le8\sigma^2$. In it, each contestant buys $n^*=V/(4p)$ drafts, spending a quarter of the prize on compute whatever its price, and chooses human input $x^*=kV/(4\sigma)$, which increases as AI output becomes more uniform ($\sigma$ falls). Total spending is
\[
\T\;=\;\frac V2\;+\;\frac{kV^2}{16\sigma^2}.
\]
Total spending does not depend on the price of compute and increases in the uniformity of AI output, reaching the whole prize when $kV=8\sigma^2$.
\end{proposition}

\begin{proof}
By Lemma~\ref{lem:extra}, a contestant who chooses $(n,x)$ against $(n^*,x^*)$ wins with probability $z/(z+z^*)$, where $z=ne^{x/\sigma}$ and $z^*=n^*e^{x^*/\sigma}$. The derivative of this probability with respect to $z$ is $z^*/(z+z^*)^2$, which equals $1/(4z^*)$ at $z=z^*$. Since $\partial z/\partial n=e^{x/\sigma}$ and $\partial z/\partial x=z/\sigma$, at $(n,x)=(n^*,x^*)$ the derivative of the probability is $1/(4n^*)$ with respect to $n$ and $1/(4\sigma)$ with respect to $x$. Human input is positive, because its marginal value is always positive while $c'(0)=0$. So the first-order conditions are $V/(4n^*)=p$ and $V/(4\sigma)=c'(x^*)=x^*/k$, which give $n^*=V/(4p)$ and $x^*=kV/(4\sigma)$, and total spending is $2pn^*+2c(x^*)=V/2+(x^*)^2/k=V/2+kV^2/(16\sigma^2)$. Payoffs cannot be negative, because a contestant can buy almost no drafts and no human input, which costs almost nothing. Each contestant's payoff is $(V-\T)/2$, so an equilibrium requires $\T\le V$, that is, $kV\le8\sigma^2$. Appendix~A shows that, when this holds, no deviation is profitable.
\end{proof}

Proposition~\ref{prop:benchmark} distinguishes between the price of compute, the quantity of compute, and the money spent on compute. In equilibrium, the contestants choose the same human input, and so only their shares of drafts matter for who wins (Lemma~\ref{lem:lottery}). With $n$ drafts each, the marginal value of drafts is therefore inversely proportional to the total number of drafts, and contestants buy drafts until this marginal value equals the price. So a fall in the price is fully absorbed by a rise in the quantity, and the money spent on compute stays at half the prize, which is what a standard two-player lottery contest dissipates in total. To understand why the price of compute does not affect spending on human input, recall that more drafts raise everyone's best draft by the same $\sigma\ln n$, and so leave the contest as close as before. By contrast, the uniformity of AI output does affect spending on human input. When drafts vary less, the contest is closer, so a unit of human input is more likely to decide who wins, and contestants choose more of it. This echoes the classic result that less noise in a ranking results in more effort \citep{lazear1981}, with the noise here coming from a shared AI model. The equilibrium exists until total spending would exceed the prize, at which point a contestant would rather drop out (we return to the question of existence in Section~\ref{sec:exist}).
\section{Cheap Compute and the Shape of AI Output}\label{sec:paradox}

In this section, we extend the analysis beyond steady room and show how the price of compute affects spending when quality has a ceiling or a long tail.

\subsection{Compute and the tie density}\label{sec:tie}

Away from steady room ($\xi=0$), that is, with a ceiling ($\xi <0$) or a long tail ($\xi >0$), more compute changes not only the level of contestants' best drafts but also how far apart they are. To see this, suppose that both contestants have $n$ drafts, and let $D_n=A_2-A_1$ be the gap between their best drafts. Contestant 1 wins if $x_1-x_2>D_n$. Therefore, when both contestants choose the same human input, the marginal value of human input is $V$ times the density of $D_n$ at zero, which we call the \emph{tie density} and write $\lambda(n)$; we write $\lambda_1=\lambda(1)$ for the tie density with a single draft each. Intuitively, the tie density measures how likely the AI parts of the two scores are to be very close to each other.

\begin{lemma}[Compute stretches the gap]\label{lem:stretch}
With $n$ drafts each, the gap between the contestants' best drafts, $D_n=A_2-A_1$, has the same distribution as $n^\xi D_1$, where $D_1$ is the gap between two single drafts. Hence the tie density is
\[
\lambda(n)\;=\;\lambda_1\,n^{-\xi},
\]
where $\lambda_1$, the tie density with a single draft each, is inversely proportional to $\sigma$.
\end{lemma}

\begin{proof}
By Lemma~\ref{lem:bestof}, $A_i$ has the distribution of $b_n+n^\xi Y_i$, so $D_n=A_2-A_1$ has the distribution of $n^\xi(Y_2-Y_1)=n^\xi D_1$: the shift $b_n$ cancels. Stretching a random variable by a factor $s$ divides its density at zero by $s$, so the density of $D_n$ at zero is $n^{-\xi}$ times that of $D_1$. Finally, if $f$ is the density of a single draft, the density of $D_1=Y_2-Y_1$ at $u$ is $\int f(y)f(y+u)\,dy$, so $\lambda_1=\int f(y)^2\,dy$. This is finite because $f$ is bounded: $\int f^2\le\max f\int f=\max f$. It is inversely proportional to $\sigma$ because a draft with scale $\sigma$ is $\sigma$ times a draft with scale one, so its density is $f_1(y/\sigma)/\sigma$, where $f_1$ is the density with scale one, and $\int f(y)^2\,dy=\frac1\sigma\int f_1(z)^2\,dz$.
\end{proof}

Lemma~\ref{lem:stretch} shows that with a ceiling ($\xi <0$), the tie density grows with compute: more drafts make near-ties more likely, and so a small human edge decides more contests. With a long tail ($\xi>0$), the tie density instead shrinks with compute. With steady room ($\xi=0$), it is constant at $\lambda_1=1/(4\sigma)$ (Appendix~B, Step~4), which explains why the price of compute does not affect spending on human input in Proposition~\ref{prop:benchmark}. Furthermore, whatever the shape, more uniform output (lower $\sigma$) makes near-ties more likely: the tie density is inversely proportional to $\sigma n^\xi$.

\subsection{The paradox of cheap compute}

We now study symmetric equilibria in pure strategies, in which both contestants choose the same number of drafts $n^*$ and human input $x^*$.\footnote{In our two-contestant model, this is without loss of generality: every pure-strategy equilibrium is symmetric. Contestant 1 wins if $A_2-A_1<x_1-x_2$. The best of $n$ drafts has a density that is positive on a half-line or on the whole line, so the density $w$ of $A_2-A_1$ is positive everywhere, and both contestants' chances of winning respond to human input at the same rate, $w(x_1-x_2)>0$. Since $c'(0)=0$, both inputs are positive, and the first-order conditions $x_1/k=Vw(x_1-x_2)=x_2/k$ give $x_1=x_2$. With equal human input, Lemma~\ref{lem:lottery} gives the first-order conditions for compute $Vn_2/(n_1+n_2)^2=p=Vn_1/(n_1+n_2)^2$, so $n_1=n_2$. Hence the existence result in Section~\ref{sec:exist} covers all pure-strategy equilibria, not just symmetric ones.}

\begin{proposition}[Symmetric equilibrium]\label{prop:eq}
Suppose both contestants choose $(n^*,x^*)$ in a pure-strategy equilibrium. Then:
\begin{enumerate}[label=(\alph*)]
\item each contestant spends a quarter of the prize on compute, $pn^*=V/4$, whatever the price $p$, so the number of drafts, $n^*=V/(4p)$, rises as the price falls;
\item human input is $x^*=kV\lambda(n^*)=kV\lambda_1\,(n^*)^{-\xi}$;
\item total spending is
\[
\T\;=\;\frac V2\;+\;kV^2\lambda_1^2\,(n^*)^{-2\xi}.
\]
\end{enumerate}
\end{proposition}

\begin{proof}
(a) Hold human input at $x^*$ and let a contestant change only the number of drafts. By Lemma~\ref{lem:lottery}, the payoff is $Vn/(n+n^*)-pn-c(x^*)$. Its derivative, $Vn^*/(n+n^*)^2-p$, must be zero at $n=n^*$, which gives $V/(4n^*)=p$.

(b) Hold the number of drafts at $n^*$ and let a contestant change only human input. The payoff of input $x$ is $V\Pr(D_{n^*}<x-x^*)-pn^*-c(x)$, whose derivative at $x=x^*$ is $V\lambda(n^*)-x^*/k$. If $x^*$ were zero, this derivative would be positive, so $x^*>0$ and the derivative must be zero, giving the first equality. The second equality follows from Lemma~\ref{lem:stretch}.

(c) By part (a), total spending is $2pn^*+2c(x^*)=V/2+(x^*)^2/k$, and part (b) then gives the result.\end{proof}

Thus, the price of compute affects total spending only through human input, which depends on the shape of AI output through the tie density at the equilibrium number of drafts.\footnote{Theorem~\ref{thm:paradox} extends to $N >  2$ contestants. By the argument of Lemma~\ref{lem:lottery}, each contestant spends $(N-1)V/N^2$ on compute, whatever its price. By Lemma~\ref{lem:bestof}, the gap between a contestant's best draft and the highest of her rivals' best drafts scales with $(n^*)^\xi$, so the tie density, and with it human input, is proportional to $(n^*)^{-\xi}$. Total spending therefore moves with the price of compute as with two contestants. We study existence only for two contestants.}

\begin{theorem}[The paradox of cheap compute]\label{thm:paradox}
Across symmetric pure-strategy equilibria at different prices of compute, cheaper compute raises total spending if quality has a ceiling ($\xi<0$), leaves it unchanged under steady room ($\xi=0$), and lowers it if quality has a long tail ($\xi>0$).
\end{theorem}

\begin{proof}
By Proposition~\ref{prop:eq}, $\T=V/2+kV^2\lambda_1^2(n^*)^{-2\xi}$, and a fall in $p$ raises $n^*=V/(4p)$. So a fall in $p$ raises $\T$ if $\xi<0$, leaves it unchanged if $\xi=0$, and lowers it if $\xi>0$.
\end{proof}

The intuition is as follows. First, for the same reason as in Section~\ref{sec:benchmark}, spending on compute does not depend on its price: for any shape $\xi$, and with equal human input in equilibrium, only shares of drafts matter for who wins. Second, compute also changes how close the contestants' best drafts are, which affects the value of human input. With a ceiling, cheaper compute pushes both contestants' best drafts toward the ceiling, and so closer together, which makes human input more likely to decide who wins. Spending on human input therefore rises, and with it total spending. With a long tail, by contrast, cheaper compute spreads the contestants' best drafts apart, which makes human input less likely to decide who wins. Spending on human input therefore falls, and with it total spending.

We emphasize that AI and human input do not interact in producing quality: they simply add up in the score. Instead, they interact through competition. By Lemma~\ref{lem:stretch}, more drafts make near-ties more likely when $\xi<0$, and so raise the marginal value of human input, while they make near-ties less likely when $\xi>0$, and so lower it. Therefore, cheaper compute raises the demand for human input with a ceiling and lowers it with a long tail. In this sense, competition makes AI and human input complements in the first case and substitutes in the second.

The mechanism behind Theorem~\ref{thm:paradox} does not depend on the GEV family: more generally, cheaper compute raises total spending exactly when it raises the tie density, and the GEV family pins down the direction through the shape $\xi$.\footnote{Proposition~\ref{prop:eq} uses the GEV family only in the last step of part (b), through Lemma~\ref{lem:stretch}. So for any distribution of draft quality with a density $f$ for which $\lambda(n)=\int[nF(y)^{n-1}f(y)]^2\,dy$ is finite at the equilibrium number of drafts, across symmetric pure-strategy equilibria at different prices, $pn^*=V/4$ and $\T=V/2+kV^2\lambda(n^*)^2$, so that total spending is higher at the lower price exactly when $\lambda$ is higher at the larger $n^*$. The GEV family adds the power law $\lambda(n)=\lambda_1n^{-\xi}$ and, in Proposition~\ref{prop:exist}, conditions under which the equilibrium exists.}

\vspace{0.2cm}

\begin{figure}[h]
\centering
\includegraphics[width=\textwidth]{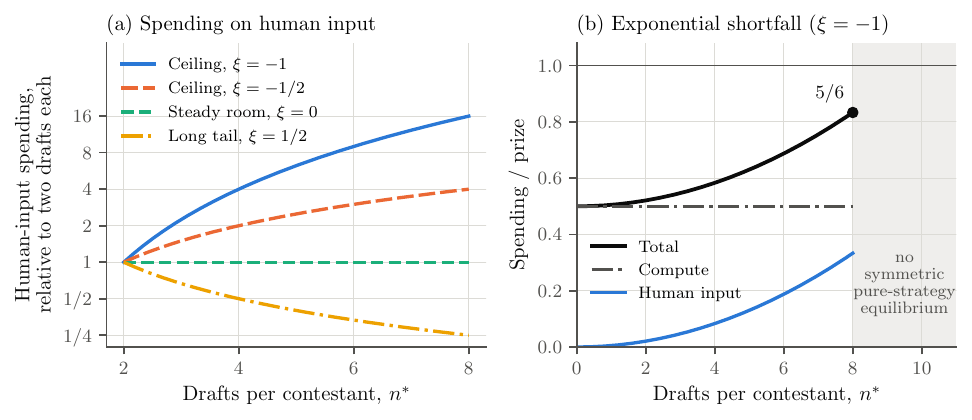}
\caption[The paradox of cheap compute]{{\centering The paradox of cheap compute.\par}\vspace{0.35cm}
Notes: The horizontal axis is the number of drafts per contestant, $n^*=V/(4p)$, which rises as compute gets cheaper. Panel (a): spending on human input in the symmetric pure-strategy equilibrium, wherever it exists, relative to its level with two drafts each, on a log scale; it is proportional to $(n^*)^{-2\xi}$ (Proposition~\ref{prop:eq}). Panel (b): exponential shortfall, with $V=1$, $\sigma=1$, and $c(x)=24x^2$. The symmetric pure-strategy equilibrium exists up to $n^*=8$ drafts each, that is, down to the price $\hat p=1/32$, where total spending is five-sixths of the prize (dot), and not beyond (shaded; Proposition~\ref{prop:exist}).}
\label{fig:paradox}
\end{figure}

Figure~\ref{fig:paradox} illustrates. Panel (a) shows how the shape of AI output determines the effect of compute on spending on human input. As cheaper compute raises the number of drafts, spending on human input grows with a ceiling, stays constant with steady room, and shrinks with a long tail, and it changes faster the further $\xi$ is from zero. In all cases, spending on compute stays at half the prize as the price of compute changes. Panel (b) shows spending on human input and total spending as proportions of the prize, alongside the constant spending on compute, for the ceiling case with exponential shortfall ($\xi=-1$).

\newpage

In Section~\ref{sec:benchmark}, we found that with steady room ($\xi=0$), spending on human input increases with the uniformity of AI output. This result extends naturally to every shape $\xi$ of AI output: by Proposition~\ref{prop:eq}(b), spending on human input rises with the tie density; and by Lemma~\ref{lem:stretch}, the tie density is inversely proportional to $\sigma$, and so rises as AI output becomes more uniform. We note, however, that the paradox of cheap compute does not require uniform AI output: Theorem~\ref{thm:paradox} holds for every $\sigma$, and with a ceiling, compute itself brings contestants' best drafts closer together.

\subsection{Existence}\label{sec:exist}

Proposition~\ref{prop:eq} describes the symmetric equilibrium if there is one. For a given shape $\xi$, whether there is one depends only on spending on human input as a share of the prize, $\theta=kV\lambda_1^2\,(n^*)^{-2\xi}$.

\begin{proposition}[Existence]\label{prop:exist}
There is a number $\bar\theta_\xi\in(0,\frac12]$ such that the symmetric pure-strategy equilibrium exists if and only if spending on human input is at most a share $\bar\theta_\xi$ of the prize. The threshold $\bar\theta_\xi$ depends only on the shape $\xi$. With steady room ($\xi=0$), $\bar\theta_0=\frac12$; with exponential shortfall ($\xi=-1$), $\bar\theta_{-1}=\frac13$.
\end{proposition}

\begin{proof}
The proof is in Appendix~B, with the threshold for $\xi=-1$ in Appendix~C.
\end{proof}

Intuitively, when spending on human input is high relative to the prize, a contestant may gain from changes that Proposition~\ref{prop:eq} does not check, such as dropping out (as in an all-pay auction, which has no pure-strategy equilibrium) or changing drafts and human input together. Thus, the equilibrium exists only up to a threshold, which is at most one half, since spending on compute is already half the prize. With steady room, the equilibrium survives until dropping out pays, so the threshold is one half; with exponential shortfall, cutting drafts and human input a little pays earlier, so the threshold is one third.

With a ceiling or a long tail, $\theta$ moves monotonically with the price of compute, so the equilibrium exists over a whole range of prices, as the following corollary shows.\footnote{Beyond this range of prices, we do not characterize equilibrium play. With a ceiling, as compute becomes very cheap, we conjecture that the contest approaches an all-pay auction in human input because the AI part of the score becomes nearly deterministic once contestants buy enough drafts, with total spending then dissipating almost the whole prize as in all-pay auctions \citep{baye1996} and standard contests with small noise \citep{ewerhart2017}. The paradox of cheap compute would then continue in mixed strategies.}

\begin{corollary}[Equilibrium with cheaper compute]\label{cor:exist}
With a ceiling or a long tail, let $\hat p$ be the price of compute at which spending on human input equals a share $\bar\theta_\xi$ of the prize.
\begin{enumerate}[label=(\alph*)]
\item With a ceiling ($\xi<0$), the symmetric pure-strategy equilibrium exists if and only if $p\ge\hat p$. Over this range, cheaper compute strictly raises total spending, up to a share $\frac12+\bar\theta_\xi$ of the prize.
\item With a long tail ($\xi>0$), the symmetric pure-strategy equilibrium exists if and only if $p\le\hat p$. Over this range, cheaper compute strictly lowers total spending, toward half the prize.
\end{enumerate}
\end{corollary}

\begin{proof}
By Proposition~\ref{prop:exist}, the equilibrium exists if and only if $\theta\le\bar\theta_\xi$, and $\T=V(\frac12+\theta)$. Since $n^*=V/(4p)$, we have $\theta=kV\lambda_1^2(4p/V)^{2\xi}$. So $\theta$ is continuous and strictly monotone in $p$. As $p$ falls from infinity to zero, $\theta$ rises from zero without bound if $\xi<0$, and falls from infinity toward zero if $\xi>0$. So $\hat p$ exists and is unique, the condition $\theta\le\bar\theta_\xi$ holds exactly when $p\ge\hat p$ if $\xi<0$ and when $p\le\hat p$ if $\xi>0$, and $\T=V(\frac12+\theta)$ moves strictly with $\theta$. Solving $\theta=\bar\theta_\xi$ gives $\hat p=\frac V4\big(\bar\theta_\xi/(kV\lambda_1^2)\big)^{1/(2\xi)}$.
\end{proof}

\section{Unequal Contestants}\label{sec:hetero}

Contestants may differ in ability. A shared AI model levels automatable abilities, such as fluent writing \citep{noy2023,brynjolfsson2025,dellacqua2026}. However, even with the use of AI, contests can remain unequal because of differences in non-automatable abilities that the contestants start with, such as differences in domain expertise or access to proprietary data. We capture such differences as a head start. To isolate the role of the head start, we assume that both contestants have the same number of AI drafts $n$ and choose only human input.

Formally, the leader, contestant 1, has score $Q_1=\Delta+A_1+x_1$ with head start $\Delta>0$, while the underdog has score $Q_2=A_2+x_2$. Let $G_1$ be the distribution function of the gap $D_1$ between two single drafts, and let $g_n$ be the density of $D_n$, so that $g_n(0)=\lambda(n)$.

\begin{proposition}[A head start]\label{prop:head}
Let both contestants have $n$ drafts. In any pure-strategy equilibrium:
\begin{enumerate}[label=(\alph*)]
\item Both contestants choose the same human input, $\hat x=kVg_n(\Delta)\le kV\lambda(n)$, so the contest is less intense than an even one.
\item The leader wins with probability $G_1(\Delta n^{-\xi})$. More compute (higher $n$) raises the leader's winning probability if quality has a ceiling ($\xi<0$), leaves it unchanged under steady room ($\xi=0$), and lowers it if quality has a long tail ($\xi>0$), while more uniform AI output (lower $\sigma$) raises it, whatever the shape.
\end{enumerate}
Moreover:
\begin{enumerate}[label=(\alph*),resume]
\item There is a number $\bar\theta^H_\xi>0$ such that, for every head start $\Delta>0$, a pure-strategy equilibrium exists if spending on human input in an even contest with $n$ drafts is at most a share $\bar\theta^H_\xi$ of the prize. The threshold $\bar\theta^H_\xi$ depends only on the shape $\xi$. For the two shapes solved in Proposition~\ref{prop:exist}, $\bar\theta^H_0>\bar\theta_0=\frac12$ and $\bar\theta^H_{-1}>\bar\theta_{-1}=\frac13$.
\end{enumerate}
\end{proposition}

\begin{proof}
(a) Write $h$ for the density of the best of $n$ drafts. The leader wins with probability $\Pr(D_n<\Delta+x_1-x_2)$ and the underdog with probability $1-\Pr(D_n<\Delta+x_1-x_2)$, so for both contestants the marginal effect of human input on the chance of winning is $g_n(\Delta+x_1-x_2)$. This is positive: $h$ is positive on a half-line or on the whole line, so for every $u$ the product $h(y)h(y+u)$ is positive on an interval of $y$, and $g_n(u)=\int h(y)h(y+u)\,dy>0$. Since $c'(0)=0$, both choose positive input, and their first-order conditions give $x_1/k=Vg_n(\Delta+x_1-x_2)=x_2/k$, so $x_1=x_2=kVg_n(\Delta)$. For the bound, by the Cauchy--Schwarz inequality, $g_n(\Delta)=\int h(y)h(y+\Delta)\,dy$ is at most $\big(\int h(y)^2\,dy\big)^{1/2}\big(\int h(y+\Delta)^2\,dy\big)^{1/2}=\int h(y)^2\,dy$, which is the density of $D_n$ at zero, $\lambda(n)$.

(b) With equal inputs, the leader wins if $D_n<\Delta$. By Lemma~\ref{lem:stretch}, $\Pr(D_n<\Delta)=\Pr(n^\xi D_1<\Delta)=G_1(\Delta n^{-\xi})$, which is strictly increasing in $\Delta n^{-\xi}$, because the density of $D_1$ is positive, as in part (a). With a ceiling, $\Delta n^{-\xi}$ rises with $n$; under steady room, it equals $\Delta$ and does not depend on $n$; with a long tail, it falls. For uniformity, a draft with scale $\sigma$ is $\sigma$ times a draft with scale one, so $D_1$ is $\sigma$ times the gap with scale one, and $G_1(\Delta n^{-\xi})=G_1^0(\Delta n^{-\xi}/\sigma)$, where $G_1^0$ is the distribution function of the gap with scale one. Since $G_1^0$ is strictly increasing, for the same reason, this rises as $\sigma$ falls.

(c) The proof is in Appendix~D.
\end{proof}

The intuition is as follows. Noise in a ranking helps underdogs \citep{kraekel2004}. With a ceiling, more compute brings contestants' best drafts closer together, which reduces the randomness that used to give the underdog a chance, and so the leader's non-automatable advantage becomes more decisive in determining the winner. With a long tail, the reverse holds: more compute spreads the best drafts apart, which dilutes the head start, and the contest moves toward a coin flip. Whatever the shape, more uniform AI output works like more compute with a ceiling: it brings contestants' best drafts closer together and so helps the leader. Part (a) adds that uneven contests are less intense than even ones, as is well known \citep{okeeffe1984,kraekel2004,brown2011}. Mirroring Proposition~\ref{prop:exist}, part (c) shows that, whatever the size of the head start, a pure-strategy equilibrium exists as long as spending on human input in an even contest is not too large relative to the prize.

\section{Implications}\label{sec:implications}

In this section, we describe some implications of our analysis for empirical work, for welfare, and for the design of contests.

\subsection{Testable predictions}

Our analysis delivers a number of testable predictions. Laboratory contests with real effort, in which human effort can be measured precisely \citep[e.g.,][]{gill2012}, offer a natural forum for testing the mechanisms behind these predictions.

\noindent\emph{With a ceiling}, as in tasks graded against a rubric:
\begin{enumerate}[label=\arabic*.]
\item Among evenly matched contestants, cheaper compute shifts spending toward human input, and total spending rises (Theorem~\ref{thm:paradox}). Consistent with this, after AI writing tools were introduced, employers on a large online labor platform stopped rewarding applications tailored to the job \citep{galdin2025} and gave more weight to applicants' work histories, which AI cannot supply \citep{cui2025}.
\item Given equal numbers of drafts, more compute makes contestants with non-automatable advantages win even more often (Proposition~\ref{prop:head}).
\end{enumerate}
\emph{With a long tail}, as in open-ended discovery:
\begin{enumerate}[label=\arabic*.,resume]
\item Among evenly matched contestants, cheaper compute lowers spending on human input, and total spending falls (Theorem~\ref{thm:paradox}).
\item Given equal numbers of drafts, more compute shrinks the win-rate advantage of contestants with non-automatable advantages (Proposition~\ref{prop:head}).
\end{enumerate}

In the laboratory, the experimenter has some control over the shape of AI output. Outside the laboratory, whether a task has a ceiling or a long tail can be determined from AI drafts alone, before any contest is observed. Specifically, draw many drafts for the task, rate their quality on the evaluator's scale, and split them into equal batches. If the best drafts of different batches get closer together as the batches get larger, the task has a ceiling; if they spread apart, it has a long tail (Lemma~\ref{lem:stretch}). Related methods based on the tail of reward scores explain and predict how best-of-$n$ sampling scales in machine learning \citep{yano2026,li2026}.

\newpage

\noindent Finally, three testable predictions hold \emph{whatever the shape of AI output}:
\begin{enumerate}[label=\arabic*.,resume,beginpenalty=10000]
\item Among evenly matched contestants, spending on compute is a fixed share of the prize, whatever its price (Proposition~\ref{prop:eq}). Demand for compute therefore has unit price elasticity: halving the price doubles the number of drafts but leaves AI providers' revenue from each contest unchanged.
\item Among evenly matched contestants, spending on human input is higher when AI output is more uniform (from Proposition~\ref{prop:eq}, together with Lemma~\ref{lem:stretch}).
\item Given equal numbers of drafts, more uniform AI output makes contestants with non-automatable advantages win even more often (Proposition~\ref{prop:head}).
\end{enumerate}

\subsection{Welfare and contest design}

With a ceiling, cheaper compute raises total spending (Theorem~\ref{thm:paradox}) through an increase in spending on human input. In contests whose only purpose is to allocate a prize, this extra spending is socially wasteful, since the prize goes to one contestant either way, and so cheaper compute can lower welfare. This escalation arises because cheaper compute pushes contestants' best drafts toward the ceiling, and so reduces luck in the ranking. Since more luck in a ranking lowers effort \citep{lazear1981}, an evaluator could limit the socially inefficient escalation by reintroducing some luck, for instance through partial lotteries among applications near the funding line, as some research funders already do \citep{heyard2022} and as contest models of grant funding suggest \citep{gross2019}. In addition, because more compute makes non-automatable advantages more decisive with a ceiling (Proposition~\ref{prop:head}), an evaluator who wants to keep the contest open to newcomers may need to do more to offset such advantages, for instance by running separate competitions for early-career applicants.

With a long tail, the implications reverse. Cheaper compute lowers wasteful spending on human input (Theorem~\ref{thm:paradox}), and so there is less need to actively introduce luck. At the same time, more compute moves a contest between unequal contestants toward a coin flip (Proposition~\ref{prop:head}), and so an evaluator who wants to select the strongest contestant may need to give more weight to non-automatable advantages, such as applicants' track records.

\section{Conclusion}\label{sec:conclusion}

We have developed a model of contests in which contestants buy AI drafts, keep the best one, and add human input that AI cannot supply. Because a race in drafts is a lottery, spending on compute does not depend on its price, so cheaper compute affects total spending only through human input. Our main result is that the direction of this effect depends on the room left at the top of the distribution of AI quality. With a ceiling, cheaper compute pushes contestants' best drafts toward the ceiling, and so closer together. A small edge is then more likely to decide who wins, so human input and total spending rise: the paradox of cheap compute. With a long tail, cheaper compute instead spreads the best drafts apart, so human input and total spending fall. Thus, competition makes AI and human input, which simply add up in a contestant's score, complements with a ceiling and substitutes with a long tail. We also found that, whatever the shape, more uniform AI output raises spending on human input among evenly matched contestants, and that more compute makes non-automatable advantages more decisive with a ceiling and less decisive with a long tail. Our results suggest that, in tasks graded against a rubric (which hence have a ceiling), cheaper compute shifts competition toward what AI cannot supply and can lower welfare. Adding some luck to the ranking, for instance through partial lotteries, could limit the extra spending by making a small edge less decisive.

Our framework opens up several directions for future work. First, organizations choose how to judge submissions, and so can influence whether a contest has a ceiling or a long tail. Studying this choice would help us to understand optimal contest design when everyone has access to AI. Second, cheaper compute makes contests more expensive to fight with a ceiling but cheaper with a long tail, and so could change which contests people enter, potentially drawing talent toward open-ended discovery. Third, by changing how much non-automatable advantages matter, more compute could affect how people invest in skills long before they enter a contest. Fourth, because cheaper compute does not raise AI providers' revenue from a contest in our setting, their main reason to cut prices is to win customers from one another. The exact form of competition between providers could therefore determine how cheap compute becomes, and so how much contestants spend. Finally, our predictions can be tested in the laboratory, and the method described in Section~\ref{sec:implications} can help to determine which real-world tasks have a ceiling, which have a long tail, and how this changes as AI improves. In sum, we hope that our framework will provide a useful building block for understanding how AI changes competition for jobs, grants, procurement contracts, and innovation prizes.

\clearpage
\section*{Appendix A: Proof of Proposition~\texorpdfstring{\ref{prop:benchmark}}{1}}

This appendix completes the proof of Proposition~\ref{prop:benchmark}, which begins in Section~\ref{sec:benchmark}. There, we find the candidate equilibrium and show that the condition $kV\le8\sigma^2$ is necessary. Here we show that it is also sufficient: when it holds, no deviation from the candidate is profitable. Let contestant 1 deviate to $n=rn^*$ drafts and human input $x=x^*+t$, with $t\ge-x^*$, while contestant 2 keeps $(n^*,x^*)$. By Lemma~\ref{lem:extra}, contestant 1 wins with probability
\[
\frac{rn^*e^{(x^*+t)/\sigma}}{rn^*e^{(x^*+t)/\sigma}+n^*e^{x^*/\sigma}}\;=\;\frac{r}{r+\beta},\qquad\text{where }\beta=e^{-t/\sigma},
\]
and pays $prn^*=Vr/4$ for drafts. For a given $t$, consider the payoff from drafts, $Vr/(r+\beta)-Vr/4$. Its derivative with respect to $r$, $V\beta/(r+\beta)^2-V/4$, is decreasing in $r$ and equals $V(1/\beta-1/4)$ at $r=0$. So if $\beta\ge4$, the payoff from drafts is negative for every $r>0$. Otherwise, it is maximized where $(r+\beta)^2=4\beta$, that is, at $r=2\sqrt\beta-\beta$, where $r/(r+\beta)=1-\sqrt\beta/2$, with value
\[
V\Big(1-\frac{\sqrt\beta}{2}\Big)-\frac V4\big(2\sqrt\beta-\beta\big)\;=\;V\Big(1-\frac{\sqrt\beta}{2}\Big)^2.
\]
The candidate payoff is $V/4-c(x^*)$, so the deviation does not pay if the payoff from drafts is at most $V/4+c(x^*+t)-c(x^*)$. Since $x^*/k=V/(4\sigma)$ and $kV\le8\sigma^2$,
\[
c(x^*+t)-c(x^*)\;=\;\frac{x^*t}{k}+\frac{t^2}{2k}\;=\;\frac{Vt}{4\sigma}+\frac{t^2}{2k}\;\ge\;\frac{Vt}{4\sigma}+\frac{Vt^2}{16\sigma^2},
\]
so that
\[
\frac V4+c(x^*+t)-c(x^*)\;\ge\;V\Big(\frac12+\frac{t}{4\sigma}\Big)^2\;\ge\;0.
\]
If $\beta\ge4$, the payoff from drafts is negative, so the deviation does not pay. If $\beta<4$, then $t>-\sigma\ln4>-2\sigma$, so $\frac12+t/(4\sigma)>0$, and $1-\sqrt\beta/2>0$. It therefore suffices that $1-\sqrt\beta/2\le\frac12+t/(4\sigma)$. Writing $u=t/(2\sigma)$, so that $\sqrt\beta=e^{-u}$, this inequality reads $1-e^{-u}/2\le\frac12+u/2$, that is, $1-e^{-u}\le u$, which holds for every $u$ because $e^{-u}\ge1-u$.\hfill$\square$

\section*{Appendix B: Proof of Proposition~\texorpdfstring{\ref{prop:exist}}{3}}

Let $f$ and $F$ be the density and distribution function of a single draft, and $\bar f=\max f$. By Proposition~\ref{prop:eq}, the only candidate is $n^*=V/(4p)$ and $x^*=kV\lambda(n^*)$, and $\theta=kV\lambda(n^*)^2$.

\emph{Step 1: existence depends only on $\theta$.} Let contestant 1 deviate to $rn^*$ drafts and human input $x^*+t$, with $t\ge-x^*$, while contestant 2 keeps $(n^*,x^*)$. By Lemma~\ref{lem:bestof}, the gap $A_2-A_1$ between the best drafts has the distribution of $(n^*)^\xi\Delta_r$, where $\Delta_r=Y-B_r$, $Y$ is a single draft, and $B_r$ is an independent best of $r$ drafts.\footnote{Lemma~\ref{lem:bestof} gives $A_2-A_1=(n^*)^\xi\big[Y_2-r^\xi Y_1-(b_{rn^*}-b_{n^*})/(n^*)^\xi\big]$, and $(b_{rn^*}-b_{n^*})/(n^*)^\xi=\sigma(r^\xi-1)/\xi=b_r$ (or $\sigma\ln r=b_r$ if $\xi=0$), so $A_2-A_1=(n^*)^\xi\big[Y_2-(b_r+r^\xi Y_1)\big]$.} Let $H_r$ and $h_r$ be the distribution function and density of $\Delta_r$, so that $h_1(0)=\lambda_1$, and write $\tau=t/(n^*)^\xi$. Contestant 1 wins if $t>A_2-A_1$, that is, if $\Delta_r<\tau$, which has probability $H_r(\tau)$, and pays $prn^*=Vr/4$ for drafts. Since $c(x^*+t)-c(x^*)=x^*t/k+t^2/(2k)$, $x^*/k=V\lambda_1(n^*)^{-\xi}$, and $(n^*)^{2\xi}/k=V\lambda_1^2/\theta$, we have $c(x^*+t)-c(x^*)=V\lambda_1\tau+V\lambda_1^2\tau^2/(2\theta)$. The candidate payoff is $V/2-pn^*-c(x^*)=V/4-c(x^*)$, so the gain from the deviation is $VH_r(\tau)-Vr/4-c(x^*+t)-V/4+c(x^*)=V\big[H_r(\tau)-\frac{1+r}4\big]-\big[c(x^*+t)-c(x^*)\big]$, which is $V$ times
\[
\Phi_r(\tau)-\frac{\lambda_1^2\tau^2}{2\theta},\qquad\text{where}\quad\Phi_r(\tau)=H_r(\tau)-\frac12-\frac{r-1}4-\lambda_1\tau,
\]
and the constraint $x\ge0$, that is, $t\ge-x^*$, reads $\tau\ge-\theta/\lambda_1$, because $x^*/(n^*)^\xi=kV\lambda_1(n^*)^{-2\xi}=\theta/\lambda_1$. Write $\tau=\sigma\omega$. A draft with scale $\sigma$ is $\sigma$ times a draft with scale one, so $\Delta_r$ is $\sigma$ times its value with scale one, and, by Lemma~\ref{lem:stretch}, $\sigma\lambda_1$ does not depend on $\sigma$. So $H_r(\sigma\omega)$, $\lambda_1\sigma\omega$, and $\lambda_1^2\sigma^2\omega^2$ depend only on $\xi$, $r$, and $\omega$, and the constraint $\tau\ge-\theta/\lambda_1$ reads $\omega\ge-\theta/(\sigma\lambda_1)$. Hence the following condition depends only on $\xi$ and $\theta$. The equilibrium exists if and only if
\[
\Phi_r(\tau)\;\le\;\frac{\lambda_1^2\tau^2}{2\theta}\qquad\text{for all } r>0\text{ and }\tau\ge-\theta/\lambda_1.\tag{B1}
\]
Raising $\theta$ lowers the right-hand side and enlarges the set of $\tau$, so if (B1) holds at some $\theta$, it holds at every smaller $\theta$. Let $\bar\theta_\xi$ be the supremum of the values of $\theta$ at which (B1) holds; it depends only on $\xi$, and Steps 2 and 3 show that it is finite and positive. Then (B1) holds below $\bar\theta_\xi$ and fails above it. It also holds at $\bar\theta_\xi$: for each $r$ and each $\tau>-\bar\theta_\xi/\lambda_1$, (B1) holds at every $\theta<\bar\theta_\xi$ close enough to $\bar\theta_\xi$, and letting $\theta$ rise to $\bar\theta_\xi$ gives it at $\bar\theta_\xi$; at $\tau=-\bar\theta_\xi/\lambda_1$ it then follows because both sides of (B1) are continuous in $\tau$.

\emph{Step 2: $\bar\theta_\xi\le\frac12$.} Total spending is $\T=V(\frac12+\theta)$, and, as in the proof of Proposition~\ref{prop:benchmark}, an equilibrium requires $\T\le V$.

\emph{Step 3: $\bar\theta_\xi>0$.} Let $\ell(r)=(r-1)^2/(4(1+r))$ and $m(r)=\min\{1,\frac2e|\ln r|\}$. We use four facts.
\begin{enumerate}[label=(\roman*)]
\item By Lemma~\ref{lem:lottery}, $H_r(0)=\Pr(Y<B_r)=r/(1+r)$, so $H_r(0)-\frac12-\frac{r-1}4=\frac{r-1}{2(1+r)}-\frac{r-1}4=-\ell(r)$.
\item $h_1(u)=\int f(y)f(y+u)\,dy\le\int f^2=\lambda_1$, by the Cauchy--Schwarz inequality.
\item $\lambda_1-h_1(u)\le2\bar f^2|u|$. Write $\eta=(1+\xi y/\sigma)^{-1/\xi}$ (or $\eta=e^{-y/\sigma}$ if $\xi=0$), which is decreasing in $y$. Then $f(y)=\eta^{1+\xi}e^{-\eta}/\sigma$, and $\eta^{1+\xi}e^{-\eta}$ increases up to $\eta=1+\xi$ and decreases after it. So $f$ has a single peak and, taking $f=0$ outside the support, its total variation is $2\bar f$, and therefore $\int|f(y+u)-f(y)|\,dy\le2\bar f|u|$ (a standard property of functions of bounded variation). Hence $\lambda_1-h_1(u)=\int f(y)\big(f(y)-f(y+u)\big)\,dy\le\bar f\int|f(y)-f(y+u)|\,dy\le2\bar f^2|u|$.
\item $|h_r(u)-h_1(u)|\le\bar f\,m(r)$. Since $B_r$ has density $rF^{r-1}f$,
\[
h_r(u)\;=\;\int rF(b)^{r-1}f(b)f(u+b)\,db,
\]
which is an average of values of $f$. So both densities lie between $0$ and $\bar f$, and $|h_r(u)-h_1(u)|\le\bar f$. Also, differentiating with respect to $r$, bounding $f(u+b)$ by $\bar f$, and substituting $v=F(b)$ and then $w=v^r$,
\begin{align*}
|\partial_rh_r(u)|\;&=\;\Big|\int F(b)^{r-1}\big(1+r\ln F(b)\big)f(b)f(u+b)\,db\Big|\\
&\le\;\bar f\int_0^1v^{r-1}|1+r\ln v|\,dv\;=\;\frac{\bar f}{r}\int_0^1|1+\ln w|\,dw\;=\;\frac{2\bar f}{e\,r},
\end{align*}
where $\int_0^1|1+\ln w|\,dw=2/e$ because $1+\ln w$ has antiderivative $w\ln w$ and changes sign at $w=1/e$. Integrating from $1$ to $r$ gives $|h_r(u)-h_1(u)|\le\frac2e\bar f|\ln r|$, which together with the bound $\bar f$ gives $\bar f\,m(r)$.
\end{enumerate}
We use twice that, for $a\ge0$ and $b>0$, $a|\tau|-b\tau^2\le a^2/(4b)$ for every $\tau$. By fact (i), $\Phi_r(0)=-\ell$, so $\Phi_r(\tau)=-\ell+\int_0^\tau(h_r-\lambda_1)$. For $\tau\ge0$, facts (ii) and (iv) give $h_r-\lambda_1\le h_r-h_1\le\bar fm$, so $\Phi_r(\tau)\le-\ell+\bar fm\tau$. Taking $a=\bar fm$ and $b=\lambda_1^2/(2\theta)$, this is at most $\lambda_1^2\tau^2/(2\theta)$ for every $\tau$ if $\theta\bar f^2m^2/(2\lambda_1^2)\le\ell$. For $\tau<0$, $\Phi_r(\tau)=-\ell+\int_\tau^0(\lambda_1-h_r)$, and facts (iii) and (iv) give $\lambda_1-h_r(u)\le(\lambda_1-h_1(u))+|h_1(u)-h_r(u)|\le2\bar f^2|u|+\bar fm$, so $\Phi_r(\tau)\le-\ell+\bar f^2\tau^2+\bar fm|\tau|$. If $\theta\le\lambda_1^2/(4\bar f^2)$, then $\lambda_1^2/(2\theta)-\bar f^2\ge\lambda_1^2/(4\theta)$, so it suffices that $\bar fm|\tau|-\ell\le\lambda_1^2\tau^2/(4\theta)$. Taking $a=\bar fm$ and $b=\lambda_1^2/(4\theta)$, this holds for every $\tau$ if $\theta\bar f^2m^2/\lambda_1^2\le\ell$. Both conditions hold trivially at $r=1$, where $\ell=m=0$, and the first is implied by the second. Hence (B1) holds whenever
\[
\theta\;\le\;\Big(\frac{\lambda_1}{\bar f}\Big)^2\min\Big\{\frac14,\ \inf_{r\ne1}\frac{\ell(r)}{m(r)^2}\Big\}.
\]
For $r\ne1$, the ratio $\ell/m^2$ is continuous and positive, with limits $\frac14$ as $r\to0$ (where $m=1$ and $\ell\to\frac14$), $e^2/32$ as $r\to1$ (where $\ell\approx(r-1)^2/8$ and $m\approx\frac2e|r-1|$), and infinity as $r\to\infty$ (where $m=1$ and $\ell\to\infty$), so its infimum is positive, and $\bar\theta_\xi>0$.

\emph{Step 4: the two values.} With $\xi=0$, $\lambda_1=1/(4\sigma)$: by Lemma~\ref{lem:extra}, with one draft each, a contestant who has $t$ more human input wins with probability $1/(1+e^{-t/\sigma})$, whose derivative at $t=0$ is $1/(4\sigma)$. So $\theta=kV/(16\sigma^2)$, and Proposition~\ref{prop:benchmark} shows that the equilibrium exists if and only if $kV\le8\sigma^2$, that is, $\theta\le\frac12$. With exponential shortfall ($\xi=-1$), Appendix~C shows that $\bar\theta_{-1}=\frac13$.\hfill$\square$

\section*{Appendix C: The Threshold with Exponential Shortfall}

This appendix completes the proof of Proposition~\ref{prop:exist} by showing that, with exponential shortfall ($\xi=-1$), the symmetric equilibrium exists if and only if $\theta\le\frac13$, so that $\bar\theta_{-1}=\frac13$. Quality has a ceiling at $-\sigma/\xi=\sigma$. A single draft falls short of the ceiling by more than $s\ge0$ with probability $F(\sigma-s)=e^{-s/\sigma}$, so the shortfall $S_i$ of contestant $i$'s best draft below the ceiling is exponential with mean $\sigma/n_i$: $\Pr(S_i>s)=F(\sigma-s)^{n_i}=e^{-n_is/\sigma}$.

\emph{Winning.} Suppose contestant $a$ has $d\ge0$ more human input than contestant $b$. Then $a$ loses if $S_a>S_b+d$. Conditional on $S_b$, this has probability $e^{-n_a(S_b+d)/\sigma}$, so its probability is
\[
E\big[e^{-n_a(S_b+d)/\sigma}\big]\;=\;e^{-n_ad/\sigma}\,E\big[e^{-n_aS_b/\sigma}\big]\;=\;e^{-n_ad/\sigma}\,\frac{n_b}{n_a+n_b},\tag{C1}
\]
where the last step uses $E[e^{-n_aS_b/\sigma}]=\Pr(S_a>S_b)$, which is $n_b/(n_a+n_b)$ by Lemma~\ref{lem:lottery}.

\emph{The candidate.} A single draft has density $f(y)=e^{-(\sigma-y)/\sigma}/\sigma$ below the ceiling, so $\lambda_1=\int f^2=\int_{-\infty}^\sigma e^{-2(\sigma-y)/\sigma}\,dy/\sigma^2=1/(2\sigma)$, and by Lemma~\ref{lem:stretch} the tie density, $\lambda(n)=\lambda_1n=n/(2\sigma)$, is proportional to compute. Write $\mu=n^*/\sigma$. Since $\lambda(n^*)=\mu/2$, the candidate has $x^*=kV\mu/2$, and $\theta=kV\mu^2/4$. Since $c(x^*)=\theta V/2$, each contestant's payoff is $U^*=V/4-c(x^*)=V(1-2\theta)/4$, which is positive if $\theta\le\frac13$.

\emph{A bound on deviations.} Let contestant 1 deviate to $rn^*$ drafts and human input $x^*+t$, while contestant 2 keeps $(n^*,x^*)$. Contestant 1's payoff is $V\Pr(\text{win})-Vr/4-c(x^*+t)$, since $prn^*=Vr/4$. If $t\ge0$, (C1) with $n_a=rn^*$, $n_b=n^*$, and $d=t$ gives $\Pr(\text{win})=1-e^{-r\mu t}/(1+r)$, which is at most $1-(1-r\mu t)/(1+r)=(1+\mu t)\,r/(1+r)$ because $e^{-y}\ge1-y$. If $t\le0$, contestant 2 has $d=-t$ more human input, and contestant 1 wins exactly when contestant 2 loses, so (C1) with $n_a=n^*$ and $n_b=rn^*$ gives $\Pr(\text{win})=e^{\mu t}\,r/(1+r)$. In both cases
\[
V\Pr(\text{win})\;\le\;W(t)\,\frac{r}{1+r},\qquad\text{where}\quad W(t)=\begin{cases}V(1+\mu t)&\text{if }t\ge0,\\ Ve^{\mu t}&\text{if }t\le0,\end{cases}
\]
with equality if $t\le0$. So contestant 1 does no better than in a lottery for a prize $W(t)$ against a rival who spends $V/4$ on drafts, less the cost $c(x^*+t)$. In that lottery, the derivative of the payoff $Wr/(1+r)-Vr/4$ with respect to $r$, $W/(1+r)^2-V/4$, is decreasing in $r$ and equals $W-V/4$ at $r=0$. So if $W\le V/4$, the payoff is negative for every $r>0$, and contestant 1's payoff is below $-c(x^*+t)\le0\le U^*$. If $W>V/4$, the payoff is maximized where $(1+r)^2=4W/V$, that is, at $r=2\sqrt{W/V}-1>0$, where $W/(1+r)=\sqrt{WV}/2$ and $Vr/4=\sqrt{WV}/2-V/4$, with value $W-\sqrt{WV}+V/4=(\sqrt W-\sqrt V/2)^2$. Contestant 1's payoff is then at most
\[
\psi(t)\;=\;\Big(\sqrt{W(t)}-\frac{\sqrt V}{2}\Big)^2-c(x^*+t),
\]
with equality if $t\le0$ and $r$ is chosen optimally.

\emph{Sufficiency.} Expanding the square,
\[
\Big(\sqrt{W(t)}-\frac{\sqrt V}2\Big)^2\;=\;\begin{cases}V\big[(1+\mu t)-(1+\mu t)^{1/2}+\frac14\big]&\text{if }t\ge0,\\ V\big[e^{\mu t}-e^{\mu t/2}+\frac14\big]&\text{if }t\le0.\end{cases}
\]
Both expressions equal $V/4$ at $t=0$, so $\psi(0)=U^*$. Both have derivative $V\mu/2$ at $t=0$, which equals $c'(x^*)=x^*/k$, so $\psi'(0)=0$ from both sides. Differentiating twice, for $t>0$, $\psi''(t)=\frac{V\mu^2}{4}(1+\mu t)^{-3/2}-\frac1k$. For $t<0$, writing $q=e^{\mu t/2}$, which lies in $(\frac12,1)$ because $W(t)>V/4$, $\psi''(t)=V\mu^2\big(q^2-\frac q4\big)-\frac1k=\frac{V\mu^2}{2}\,q\big(2q-\frac12\big)-\frac1k$. Since $(1+\mu t)^{-3/2}\le1$ and $q(2q-\frac12)\le\frac32$, both are at most $\frac{3V\mu^2}{4}-\frac1k=\frac{3\theta-1}{k}$, which is nonpositive if $\theta\le\frac13$. As $\psi'$ is continuous at $t=0$, $\psi$ is concave on the whole range where $W(t)>V/4$, with its maximum at $t=0$, and so no deviation is profitable.

\emph{Necessity.} If $\theta>\frac13$, then $\psi''(t)>0$ for $t<0$ close to zero, because $\psi''(t)$ tends to $(3\theta-1)/k$ as $t$ rises to zero. Because $\psi(0)=U^*$ and $\psi'(0)=0$, $\psi(t)>U^*$ for such $t$, and for $t\le0$ the bound is attained. So cutting human input slightly, and buying $r=2e^{\mu t/2}-1<1$ times as many drafts, is profitable.\hfill$\square$

\section*{Appendix D: Proof of Proposition~\texorpdfstring{\ref{prop:head}}{4}(c)}

As in part (a), with $\Delta=0$ each contestant chooses human input $kV\lambda(n)$, so spending on human input in an even contest with $n$ drafts is a share $\theta=kV\lambda(n)^2$ of the prize. Let $s_1=\sup_{u\ne v}|g_1(u)-g_1(v)|/|u-v|$ be the steepest slope of the density $g_1$, and let $\bar\theta^H_\xi=\lambda_1^2/s_1$. Write $G_n$ for the distribution function of $D_n$. Given the other contestant's input, the leader's payoff from input $x_1$ is $VG_n(\Delta+x_1-x_2)-c(x_1)$, and the underdog's payoff from input $x_2$ is $V[1-G_n(\Delta+x_1-x_2)]-c(x_2)$. So the derivative of each contestant's payoff with respect to her own input $x_i$ is $Vg_n(\Delta+x_1-x_2)-x_i/k$. By Lemma~\ref{lem:stretch}, $g_n(u)=n^{-\xi}g_1(un^{-\xi})$, so the steepest slope of $g_n$ is $n^{-2\xi}s_1$. Since $\lambda(n)=\lambda_1n^{-\xi}$, the condition $\theta\le\bar\theta^H_\xi$ reads $kVn^{-2\xi}s_1\le1$. So when $x_i$ rises by $\delta>0$, $Vg_n(\Delta+x_1-x_2)$ changes by at most $Vn^{-2\xi}s_1\delta\le\delta/k$, while $x_i/k$ rises by $\delta/k$. The derivative is therefore non-increasing, and each contestant's payoff is concave in her own input. At $x_1=x_2=\hat x=kVg_n(\Delta)$ both derivatives are zero, so $\hat x$ is each contestant's best response to the other's $\hat x$, and $(\hat x,\hat x)$ is a pure-strategy equilibrium.

The slope $s_1$ is finite: as in fact (iii) of Appendix~B, $|g_1(u)-g_1(v)|\le\bar f\int|f(y+u)-f(y+v)|\,dy\le2\bar f^2|u-v|$, so $\bar\theta^H_\xi>0$. It depends only on $\xi$: with scale $\sigma$, $g_1(u)$ equals $1/\sigma$ times its value with scale one at $u/\sigma$, so $s_1$, like $\lambda_1^2$, scales as $1/\sigma^2$. With steady room, Lemma~\ref{lem:extra} shows that $D_1$ has the logistic distribution function $1/(1+e^{-u/\sigma})$, with density $g_1(u)=\frac1{4\sigma}\operatorname{sech}^2(z)$, where $z=u/(2\sigma)$. So $\lambda_1=1/(4\sigma)$, and $g_1'(u)=-\frac1{4\sigma^2}\operatorname{sech}^2(z)\tanh(z)$, whose absolute value is largest where $\tanh z=1/\sqrt3$, giving $s_1=1/(6\sqrt3\,\sigma^2)$ and $\bar\theta^H_0=3\sqrt3/8$. With exponential shortfall, $D_1$ is the difference of two independent exponential shortfalls with mean $\sigma$, so it has the Laplace density $e^{-|u|/\sigma}/(2\sigma)$, with $\lambda_1=1/(2\sigma)$ and $s_1=1/(2\sigma^2)$, giving $\bar\theta^H_{-1}=\frac12$.\hfill$\square$

\clearpage
\singlespacing
\bibliographystyle{experiment}
\bibliography{refs_own_style}

\end{document}